# *Superscript Sudoku: a browser-based tool for building numbered author and affiliation lists for multisite collaborative research*

Dema T. M. Palathingal[1], William Parker[1,2], Catherine A. Gao[3]*

1. Division of Pulmonary and Critical Care, Department of Medicine, University of Chicago, Chicago, Illinois

2. Department of Public Health Sciences, University of Chicago, Chicago, Illinois

3. Division of Pulmonary and Critical Care, Department of Medicine, Northwestern University Feinberg School of Medicine, Chicago, Illinois

*corresponding author: catherine.gao@northwestern.edu

# Abstract

**Objective:** To reduce the manual effort and errors of building numbered author and affiliation lists for multisite and consortium manuscripts.

**Materials and Methods:** We built Superscript Sudoku, a single-file web application that runs entirely in the browser and is hosted on GitHub Pages. It reads author rosters from spreadsheets, normalizes and merges variant affiliation spellings, numbers affiliations by first appearance, and re-numbers live as authors are reordered.

**Results:** Across five demonstration fictional rosters of 4 to 40 authors, the tool reduced 37 distinct affiliation strings to 28 institutions and flagged missing affiliations and duplicate authors. Moving one author changed 8 of 9 authors' superscripts, all updated automatically. We regularly use this tool in our own work. It is freely available at https://common-longitudinal-icu-data-format.github.io/superscript-sudoku/

**Discussion:** A lightweight, open-source tool can remove a recurring clerical burden from collaborative research.

# Background

Author lists in biomedical research keep growing. Across more than 17 million PubMed articles from 2000 to 2020, the mean number of authors per paper rose from 3.99 to 6.25, and multicenter studies averaged 12.92 authors by 2020.[1] Papers with 11 or more authors grew from 2.3% to 11.2% of the literature. Other studies have shown similar trends with team size growing each year.[2]

Multi-institutional collaborations drive much of this growth.[3] Federated data networks and common data models let many institutions analyze shared questions. The Common Longitudinal ICU data Format (CLIF) consortium, for example, harmonizes data from over 9 health systems and 39 hospitals.[4] Each resulting manuscript credits investigators from many sites, and many hold multiple appointments.

Turning a roster into a title page is clerical work, and it is time consuming[5] and error-prone. Each affiliation needs a number in order of first appearance, and every author's superscripts must point to the right institution. Rosters arrive with the same department spelled several ways ("Dept." and "Department", with and without accents). When authors are added, removed or reordered, often late in revision, every number after the change can shift. Errors at this stage misattribute institutional credit and can propagate into indexing databases.[6]

Existing tools help in part. LaTeX packages such as *authblk* number affiliations, but only for authors writing in LaTeX.[7] *AuthorArranger*, from the US National Cancer Institute, formats title pages from a templated spreadsheet.[8] None of these, to our knowledge, combines intake of fields, merging of variant affiliation spellings, error checks for missing affiliations, duplicate authors, and warning flags. Here, we describe Superscript Sudoku, an open-source web tool that converts an author roster into a correctly numbered author and affiliation list, and its design choices for features and error checking.

# Materials and methods

## Design principles

We aimed to make a tool easy to use, not needing any server, login, installation, so that anyone could use it. We wanted the scripts to run locally in the browser, and accept spreadsheets teams already keep rather than a new template. The result is a single HTML file of about 590 lines of HTML, CSS and JavaScript, served as a static page from GitHub Pages and released under the GNU General Public License v3.0. Figure 1 shows the processing pipeline.

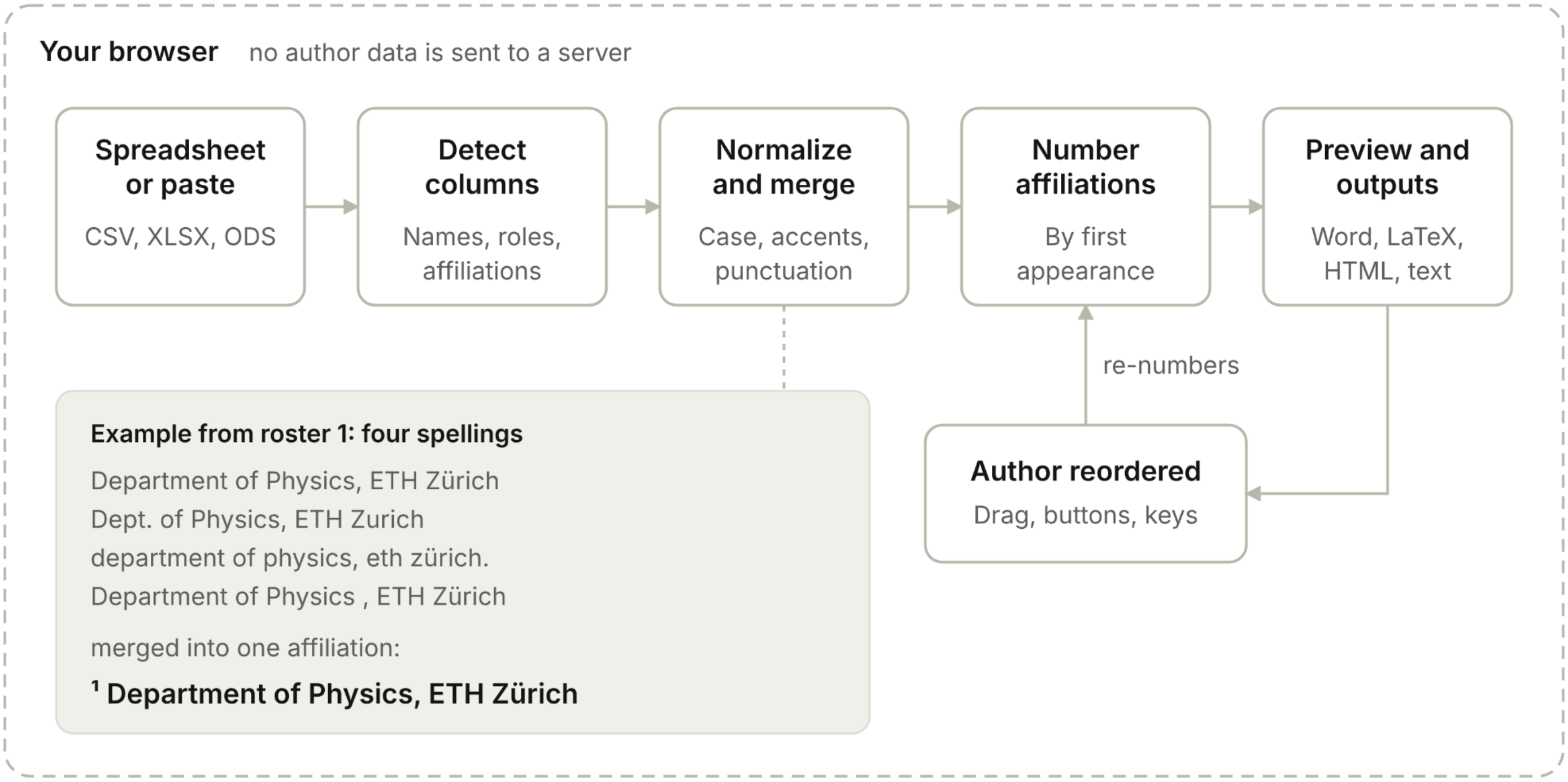

**Figure 1.** Processing pipeline. A spreadsheet or pasted roster passes through column detection and affiliation normalization to affiliation numbering, which feeds the preview, four output formats and a merge and error report. Reordering an author loops back to numbering.

## Input and column detection

Users upload a CSV, TSV, Excel (.xlsx, .xls) or OpenDocument (.ods) file, or paste cells copied from a spreadsheet. Delimited text is parsed with Papa Parse and workbooks with SheetJS, both loaded in the browser. The tool reads the header row and recognizes a full-name column or separate first, middle and last name columns. It also recognizes any number of affiliation columns and optional email, corresponding-author and equal-contribution columns, where "yes", "x" or "1" marks a role. Several affiliations in one cell can be separated by semicolons. Without a header row, the first column is taken as the name and the rest as affiliations.

## Affiliation normalization and numbering

Each affiliation string is trimmed of trailing punctuation and repeated spaces. The tool then derives a matching key: lower case, accents removed by Unicode decomposition, the abbreviation "Dept" expanded to "Department", and all punctuation and spacing removed. Strings that share a key are treated as one institution, and the most common spelling is displayed. Affiliations are numbered in order of first appearance as authors are read in their current order. Users can choose numerals or letters, collapse runs of three or more numbers into ranges (1–3) and abbreviate given names to initials.

## Live reordering

An author panel lists each author with a position number and current superscripts. Authors can be dragged with a mouse, dragged by a handle on touch screens, or moved with arrow buttons and Alt plus the up or down arrow keys. Every move re-runs the numbering, so the superscripts and the formatted preview update during the drag, and changed superscripts briefly highlight. Moves are announced to screen readers. The reordered roster can be exported as CSV.

## Quality checks and outputs

The tool lists every merge it made, with all spellings it combined, and flags authors with no affiliation and names that appear more than once. Output comes in four forms: formatted text that pastes into Word or Google Docs with true superscripts, LaTeX using \textsuperscript, HTML, and plain text with Unicode superscripts. Corresponding-author and equal-contribution footnotes are added automatically, with emails where given.

## Demonstration rosters

We tested the tool on five fictional rosters, each built to show one behavior with a result known in advance. Roster 1 (9 authors) tests merging: one department is entered four ways and one institute three ways. It also includes a pair differing by "and" versus "&" that should not merge, an author with no affiliation and a duplicated author, to test the warnings. Roster 2 (6 authors) uses separate first, middle and last name columns with hyphenated and multi-word names, to test name handling and initials. Roster 3 (6 authors) places up to four semicolon-separated affiliations in one cell. Roster 4 (4 authors) has no header row, to test the fallback column layout. Roster 5 (40 authors) tests scale: a script with a fixed random seed gave each author one to three affiliations from 12 institutions and substituted a variant spelling about 20% of the time. We ran all rosters with default settings and compared the output with the intended result. To show how one change spreads, we also moved the fifth author of roster 1 to first position and compared every author's superscripts before and after. The rosters and a script that regenerates Tables 1 from the published code are in the repository.

## Availability

Source code is available at https://github.com/Common-Longitudinal-ICU-data-Format/superscript-sudoku under the GNU General Public License v3.0, and the tool is live and freely available at https://common-longitudinal-icu-data-format.github.io/superscript-sudoku/. We welcome feature requests and bug reporting via our Github Issues.

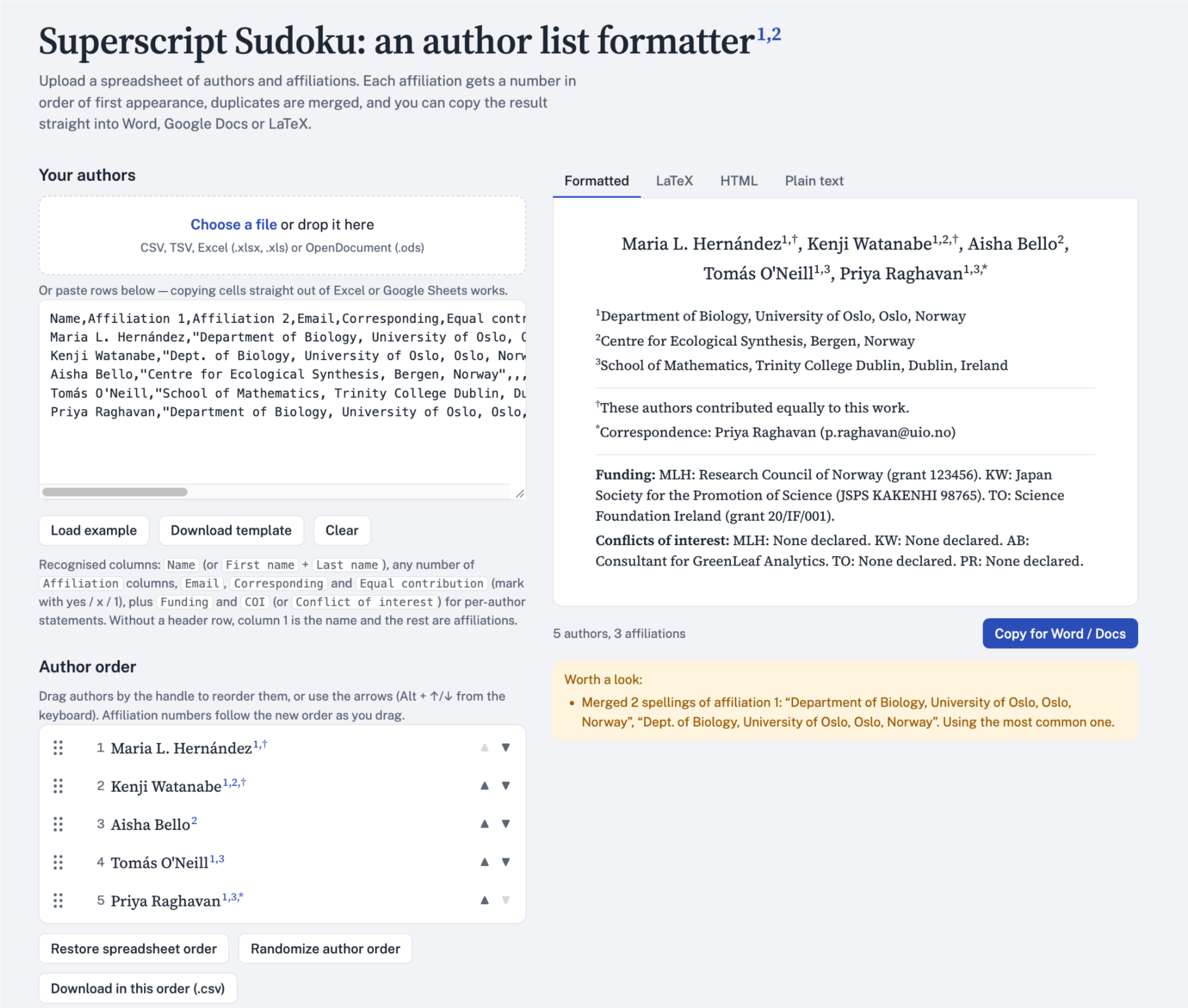

**Figure 2.** A screenshot of the app, featuring fictional examples of author load-in, re-ordering, warnings, and formatted output.

## AI assistance

Claude (Anthropic), a large language model, was used to help build the tool and to help draft this manuscript. The authors reviewed and tested code, reviewed and edited text, and take full responsibility for the content of the tool and this article.

## Results

Across five demonstration fictional rosters of 4 to 40 authors, the tool reduced 37 distinct affiliation strings to 28 numbered institutions and raised every expected warning (Table 1). We built the rosters to reproduce common real-world problems: inconsistent spelling, multiple affiliations per cell, split name columns and a missing header row. Counts below come from running the published code on these files.

**Table 1.** Results on five fictional rosters.

| Roster | Problem tested | Authors | Distinct affiliation strings | Institutions listed | Merges | Warnings |
| --- | --- | --- | --- | --- | --- | --- |
| 1 | Inconsistent spelling, missing affiliation, duplicate author | 9 | 10 | 5 | 2 | 4 |
| 2 | First, middle and last name columns | 6 | 5 | 5 | 0 | 0 |
| 3 | Several affiliations in one cell | 6 | 5 | 5 | 0 | 0 |
| 4 | No header row | 4 | 3 | 2 | 1 | 1 |
| 5 | 40-author consortium with typos | 40 | 14 | 11 | 3 | 3 |

In roster 1, one department was entered four ways: abbreviated, without accents, in lower case with a trailing period, and with extra spaces. All four became affiliation 1. A research institute written with and without a hyphen, and with its city in brackets, merged into affiliation 2. One pair did not merge: a department written once with "and" and once with "&" was listed twice. This is a deliberate choice, explained under Limitations. The tool also flagged the author with no affiliation and the author listed twice.

Reordering showed how far a single change spreads. Moving the fifth author of roster 1 to first position made her institution affiliation 1. As a result, 8 of the 9 authors' superscripts changed. The tool recalculated all of them during the drag. All names and institutions are fictional. In roster 5, the tool merged three variants ("Dept." for "Department", "Montreal" for "Montréal", and a missing hyphen) and collapsed one author's affiliations 1, 2 and 3 into the range 1–3.

We regularly use this tool in our own work handling complex multisite collaborations.

## Discussion

Superscript Sudoku turns a tedious, error-prone, formatting task into a check of the tool's output. Its value grows with the size of the team: the roster that is hardest to format by hand, a large consortium paper with many dual appointments, is where automatic numbering and merge reporting save the most time. Because numbering is recomputed on every change, late additions and reordering during revision no longer require re-checking every superscript.

The design reflects common constraints in multisite collaborations. Running entirely in the browser means unpublished author lists, emails and roles never reach a server, which avoids data-sharing questions across institutions. A single static file needs no institutional hosting, accounts or maintenance budget, and any consortium can fork it to set its own defaults. Accepting the spreadsheets teams already maintain lowers the barrier to adoption.

The tool is also deliberately transparent. Rather than silently cleaning data, it lists every merge with the spellings it combined and every likely error it found. This keeps a human in the loop for decisions about institutional credit.

## Limitations

Matching is conservative. It treats strings as the same institution only when they differ in case, accents, punctuation, spacing or the abbreviation "Dept". It will not merge "and" with "&", other abbreviations, or reordered address parts. We chose this to avoid false merges, which are harder to notice than duplicates, but users must still review the affiliation list. The tool does not yet check names against ORCID or institutions against the Research Organization Registry, and it does not generate CRediT statements. Our evaluation used fictional rosters only; we did not measure time saved or error rates in real use.

## Conclusion

As multisite research grows, so does the clerical work of crediting everyone correctly. Superscript Sudoku shows that a small, free, privacy-preserving tool can take this work off investigators' hands and make the result easier to verify.

## Acknowledgments

We would like to thank the CLIF Consortium for bringing us together, and providing the inspiration behind the tool.

## Author contributions

Dema Therese Maria Palathingal: Conceptualization; Software (developed the original authorship tool for the CLIF Consortium) Writing – review and editing. William F. Parker: Funding acquisition, Supervision, Writing – review and editing. Catherine A. Gao: Methodology; Software (rebuilt and deployed the tool, with assistance from Claude); Validation; Visualization; Writing – original draft; Writing – review and editing. All authors approved the final manuscript.

## Conflicts of interest

None

## Data availability

Source code is available at https://github.com/Common-Longitudinal-ICU-data-Format/superscript-sudoku under the GNU General Public License v3.0, and the tool is live and freely available at https://common-longitudinal-icu-data-format.github.io/superscript-sudoku/. The repository also contains the five fictional rosters used in this report and a script that regenerates Table 1; the script needs Node.js 18 or later and no other software.